%% file: main.tex
\documentclass[conference,a4paper,9pt]{IEEEtran}
\usepackage[T1]{fontenc}
\usepackage[utf8]{inputenc}
\usepackage{amsmath,amssymb,graphicx,array,booktabs,tabularx,cite}
\newcolumntype{Y}{>{\raggedright\arraybackslash}X}
\begin{document}
\title{Deployment-Efficiency Claims in Federated IoT Intrusion Detection: Evidence, Complexity, and Cost Trade-offs}
\author{\IEEEauthorblockN{Shakib Komasi}\IEEEauthorblockA{Department of Computer Engineering\\Razi University\\Kermanshah, Iran\\Sh.komasi@razi.ac.ir}\and
\IEEEauthorblockN{Saadat Izadi}\IEEEauthorblockA{Department of Computer Engineering\\Razi University\\Kermanshah, Iran\\s.izadi@razi.ac.ir}\and
\IEEEauthorblockN{Mahmood Ahmadi$^{*}$}\IEEEauthorblockA{Department of Computer Engineering\\Razi University\\Kermanshah, Iran\\m.Ahmadi@razi.ac.ir\\$^{*}$Corresponding author}}
\maketitle
\begin{abstract}
Federated learning (FL) enables intrusion-detection models to be trained across distributed IoT and IIoT sites without centralizing raw traffic, but practical deployment depends on more than detection accuracy. In the FL-IDS literature, labels such as communication-efficient, lightweight, resource-aware, and deployment-ready often refer to different cost quantities, and reductions in one component may shift overhead to another. This paper conducts a targeted comparative evidence analysis of 11 FL-IDS studies selected for explicit deployment- or efficiency-oriented mechanisms and sufficient cost evidence. We decompose deployment cost into local training, communication, storage, inference, energy, and security/privacy overhead, distinguish direct measurements from numerical proxies, analytically derived relations, qualitative claims, and unreported quantities, and analyze mechanism-specific effects for feature reduction, quantization, sparsification, client selection, clustering, knowledge distillation, and lightweight models. Within the selected corpus, communication is the most frequently substantiated cost dimension, whereas energy and physical-hardware evidence are much less common. Several mechanisms reduce payload or participation while adding local computation, storage, metadata, or convergence cost, and reported percentage reductions are often not directly comparable because baselines and accounting protocols differ. The resulting claim-to-evidence framework supports technically valid deployment comparisons without collapsing heterogeneous costs into a single score.
\end{abstract}

\section{Introduction}

Federated learning (FL) is attractive for intrusion detection in distributed Internet of Things (IoT) and Industrial IoT (IIoT) environments because it supports collaborative optimization while raw traffic remains at participating sites \cite{r1}, \cite{r2}. This property is useful when security telemetry is distributed across gateways, edge nodes, or organizations that cannot freely centralize operational data. FL-based anomaly and intrusion detection therefore spans on-device industrial monitoring and resource-constrained IoT deployment \cite{r3}, \cite{r4}. The federated architecture, however, replaces centralized data movement with repeated local training, model exchange, aggregation, and synchronization, so decentralized training does not by itself imply low deployment cost.

Practical suitability is not captured by detection accuracy alone. Federated execution is sensitive to client compute capability, memory, bandwidth, availability, and participation policy \cite{r5,r6,r7}. These constraints determine whether a detector that performs well offline can train or infer within an edge-device budget. Resource-oriented FL-IDS studies consequently report model footprint, processing latency, or energy consumption \cite{r8}, \cite{r9}. Such measurements answer a different question from accuracy, F1-score, or false-positive rate: a statistically strong detector may still be impractical if local training, update traffic, or inference cost exceeds the deployment budget.

The terminology used for this problem is inconsistent. CFMD-i is framed around communication efficiency \cite{r10}, Fed-FeRe reduces input features and reports transmission and GPU effects \cite{r11}, SPIoT uses adaptive sparse submodels \cite{r12}, Sentinel communicates a compact student while retaining a larger personalized teacher locally \cite{r13}, and FATE-X combines selective updates, transfer, and distillation in a serverless-edge setting \cite{r14}. All may be described as efficient, yet the optimized object differs: input dimension, parameter count, active parameters, numerical precision, transmitted payload, local runtime, or model footprint.

The deeper issue is cost transfer. Student-only exchange can reduce communication while teacher training and storage remain local \cite{r13}; client selection can reduce participants per round while changing convergence behavior \cite{r15}; and compression can reduce payload while adding encoding, indexing, reconstruction, or error-feedback state. A valid deployment analysis must therefore distinguish a reduction in one component from a reduction in total system burden.

These distinctions also make cross-paper percentages unsafe to rank directly. The core studies report communication-volume reduction \cite{r10}, data transmission per epoch/client \cite{r11}, uplink compression \cite{r16}, and runtime under gradient compression \cite{r3}. Their denominators, baselines, participation rates, precision assumptions, and stopping conditions differ. A larger percentage consequently does not establish a more efficient system unless the accounting boundary and experiment are sufficiently aligned.

Existing FL-IDS surveys organize architectures, security concerns, and deployment challenges \cite{r17}, while broader FL reviews discuss communication, heterogeneity, privacy, and security \cite{r18}, \cite{r2}. What remains insufficiently resolved for deployment-oriented FL-IDS is whether an efficiency claim is supported by evidence for the corresponding cost dimension, whether the mechanism changes another cost term, and whether reported results are methodologically comparable.

This paper addresses that gap through a targeted comparative evidence analysis of 11 FL-IDS studies selected for explicit deployment- or efficiency-oriented mechanisms and sufficient implementation detail. The contribution is fourfold: (1) a deployment-cost vector separating local training, communication, storage, inference, energy, and security/privacy overhead; (2) an evidence scheme distinguishing direct measurement (M), numerical proxy (P), analytically derived evidence (D), qualitative claim (Q), and not reported (NR); (3) mechanism-level cost analysis for feature reduction, quantization, sparsification, client selection, clustering, knowledge distillation, and lightweight models; and (4) comparison rules that prevent baseline-dependent reductions from becoming a cross-study efficiency ranking.

\section{Related Work}

\subsection{Communication-Oriented Optimization}

Communication reduction in FL can change communication frequency, numerical precision, or the number of transmitted values. Local SGD reduces synchronization frequency \cite{r19}, while FedPAQ combines periodic averaging and quantization \cite{r20}. QSGD changes gradient precision \cite{r21}; Deep Gradient Compression and sparsified SGD transmit selected coordinates with residual or memory mechanisms \cite{r22}, \cite{r23}; FetchSGD uses sketching \cite{r24}; and sparse ternary compression targets communication under non-IID data \cite{r25}. Model compression through pruning and quantization provides a related model-size perspective \cite{r26}. These mechanisms optimize different quantities and introduce different secondary costs. FL-IDS implementations inherit the distinction: CFMD-i combines low-rank, differential, adaptive, and quantized exchange \cite{r10}, Kolluru et al. study sparsification, 8-bit quantization, and Top-k selection \cite{r16}, and Liu et al. use Top-k gradient compression \cite{r3}.

\subsection{Resource- and Heterogeneity-Aware FL}

Deployment cost also depends on which clients participate and what model they execute. Oort prioritizes client utility and system speed \cite{r5}, whereas FedCS selects clients under heterogeneous resource constraints \cite{r7}. HeteroFL allocates heterogeneous local model capacities \cite{r6}. Optimization methods address statistical heterogeneity through proximal constraints, control variates, adaptive server optimization, or local normalization \cite{r27,r28,r29,r30}. Clustered FL groups compatible clients \cite{r31}, and alternative clustering frameworks seek efficient group-specific optimization \cite{r32}. Other approaches match model components \cite{r33}, personalize local objectives \cite{r34}, \cite{r35}, adapt initialization through meta-learning \cite{r36}, model multiple client tasks \cite{r37}, or optimize for unknown target distributions \cite{r38}. In FL-IDS, SPIoT adapts sparse local structure \cite{r12}, while PerFLID uses gradient-similarity clustering for client sampling and personalized adaptation \cite{r15}. Thus, per-round payload is only one component of system cost; convergence, model state, and selection overhead also matter.

\subsection{Deployment-Efficient FL-IDS}

The selected corpus spans feature reduction \cite{r11}, sparse models \cite{r12}, communication/compression \cite{r10}, \cite{r16}, \cite{r3}, knowledge distillation \cite{r13}, \cite{r14}, resource-aware execution \cite{r8}, physical deployment measurements \cite{r9}, \cite{r4}, and convergence-oriented client selection \cite{r15}. Related FL-IDS work provides complementary context: DeepFed adds encrypted federated communication \cite{r39}; StatAvg and meta-sampling approaches address feature or data heterogeneity \cite{r40}, \cite{r41}; GRAF-IDS and PoisonShield examine robust aggregation and poisoning defenses \cite{r42}, \cite{r43}; PPFL-IDS combines privacy protection with poisoning resistance \cite{r44}; and D\"{I}oT and Fed-IIoT provide earlier IoT/IIoT federated detection designs \cite{r45}, \cite{r46}. These studies are contextual rather than additional rows in the 11-study analytical corpus. Prior surveys organize broader FL-IDS systems and challenges \cite{r17}; the narrower question addressed here is whether a deployment-efficiency claim is evidenced in the same cost dimension and what burden is transferred elsewhere.

\section{Evidence Selection And Deployment-Cost Model}

\subsection{Study Selection and Extraction}

This study is a targeted comparative evidence analysis, not a systematic literature review. The 11-study corpus \cite{r3}, \cite{r4}, \cite{r8,r9,r10,r11,r12,r13,r14,r15,r16} was selected from the locked evidence pool using five criteria: operational FL; intrusion, anomaly, or attack detection as a central task; IoT, IIoT, edge, or closely related deployment relevance; an explicit efficiency or deployability mechanism; and direct, proxy, or derivable cost evidence with sufficient implementation detail. No new database search, PRISMA flow, or screening-count claim is introduced.

For each study, extraction focuses on the variables required to interpret an efficiency claim: dataset and client construction, local model, aggregation, efficiency mechanism, participation and rounds when reported, upload/download evidence, training and convergence information, model size, memory, latency, energy, hardware, network conditions, detection performance, efficiency baseline, and trade-off. Missing quantities remain NR rather than being estimated.

\subsection{Evidence Types and Cost Vector}

Evidence is coded by provenance rather than quality. M denotes a direct reported measurement of the claimed quantity; P a numerical proxy that indirectly represents a cost; D a relation defensibly derived from the mechanism and stated assumptions; Q a qualitative efficiency statement without sufficient numerical evidence; and NR a quantity not reported. The categories are non-ordinal: a derivation can explain mechanism behavior but does not replace device-level measurement.

Deployment cost is represented as 
\[ C_{dep}=(C_{train},C_{comm},C_{store},C_{inf},C_{energy},C_{sec}) \]
 where the terms denote local training/computation, communication, model/state storage, inference computation or latency, energy, and security/privacy overhead. These components are not summed because their units differ. Accordingly, deployment efficiency is interpreted dimension by dimension rather than as a single aggregate cost. Secure aggregation illustrates why the final component must remain explicit: privacy-preserving aggregation adds protocol and cryptographic work rather than providing protection at zero cost \cite{r47}.

With the evidence categories and deployment-cost vector defined, Table~\ref{tab:evidence} consolidates the 11 core studies across datasets, client settings, efficiency mechanisms, communication/resource evidence, hardware, detection impact, and principal evidence type. This consolidated view enables each efficiency claim to be traced to the specific deployment-cost dimension for which supporting evidence is available. It also provides a common analytical basis for identifying where reported savings are accompanied by unmeasured or transferred costs.

Table~\ref{tab:evidence} makes clear that ``efficiency'' is operationalized through different quantities and experimental boundaries; it therefore supports structured evidence analysis rather than a cross-study leaderboard. This heterogeneity motivates the more explicit mechanism-level and evidence-provenance analyses developed below.

\input{table1}

\subsection{Communication Model}

Let $K$ denote the total number of clients, $S_r$ the participating client set in round $r$, $m_r = |S_r|$, $R$ the number of communication rounds, $E$ the number of local epochs, $n_k$ the samples held by client $k$, $P$ the number of transmitted/trainable parameters, $b$ the baseline bits per value, $q < b$ a quantized precision, $s \in (0,1]$ the active/transmitted parameter fraction, $P_T$ and $P_S$ teacher and student parameter counts, and $C_{\mathrm{index}}$ sparse index or metadata cost. Let $U_{k,r}$ and $D_{k,r}$ denote client $k$'s uplink and downlink payloads in round $r$. Total logical communication is 
\begin{equation} C_{comm}=\sum_{r=1}^{R}\sum_{k\in S_r}(U_{k,r}+D_{k,r})\label{eq:comm}\end{equation}

For dense symmetric exchange, 
\begin{equation} C_{dense}\approx 2Pb\sum_{r=1}^{R}m_r\label{eq:dense}\end{equation}

A quantized uplink is represented as 
\begin{equation} U_{k,r}^{(q)}\approx Pq,\quad q<b\label{eq:quant}\end{equation}

whereas a sparse upload requires both values and indexing information, 
\begin{equation} U_{k,r}^{(sparse)}\approx sPb+C_{index}(sP)\label{eq:sparse}\end{equation}

Equations~(\ref{eq:comm})--(\ref{eq:sparse}) are analytical expressions used in this paper rather than reported results from the core studies. They prevent two shortcuts. First, reducing an input dimension from $d$ to $d'$ does not necessarily reduce $P$ unless the architecture or transmitted representation depends on $d$. Second, selecting fewer clients lowers per-round exchange but not necessarily total cost to a target performance.

\subsection{Comparability Rule}

Cross-study numerical evidence is classified as directly comparable, partially comparable, or not directly comparable. Direct comparison requires sufficiently aligned datasets, models, client construction, baselines, cost definitions, experimental settings, and measurement protocols. Partial comparison is restricted to mechanism behavior when material conditions differ. Results are not directly comparable when accounting quantities differ, such as communication-volume reduction, KB/epoch/client, runtime under compression, and uplink compression ratio. Accordingly, reductions reported by CFMD-i, Fed-FeRe, Kolluru et al., and Liu et al. are retained as within-study evidence rather than converted into a leaderboard.

\begin{figure*}[!t]
\centering
\includegraphics[width=0.88\textwidth]{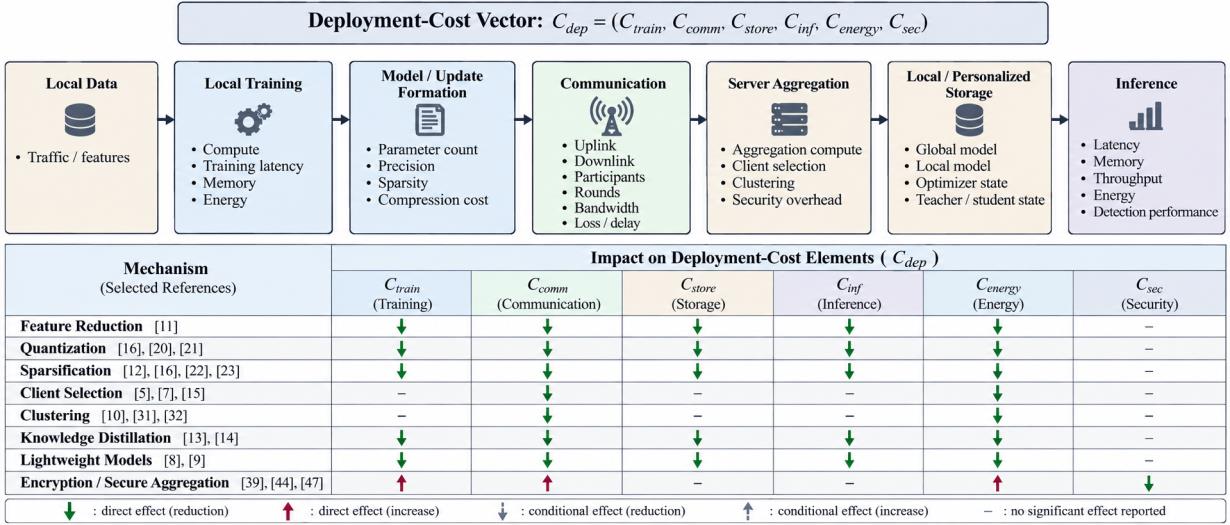}
\caption{Deployment-Cost Decomposition and Mechanism Mapping}
\label{fig:map}
\end{figure*}

Fig.~\ref{fig:map} provides the conceptual bridge between this formal cost model and the mechanism-level analysis by linking the FL-IDS execution pipeline to the six deployment-cost dimensions and showing where representative optimization mechanisms act. Solid relations indicate direct mechanism effects, whereas dashed relations identify architecture-, hardware-, or convergence-dependent effects, making cost shifting visible rather than treating every optimization as an unconditional system-level saving.

The central implication of Fig.~\ref{fig:map} is that mechanisms modify different elements of the deployment-cost vector: a reduction in communication can coexist with additional local computation, storage, metadata, or security overhead. The next section analyzes these mechanism-specific effects without collapsing them into a single efficiency score.

\section{Mechanism-Level Cost Analysis}

\subsection{Representation and Model Reduction}

Representation mechanisms reduce different objects. Feature reduction changes $d$, lightweight architectures change $P$, quantization changes $q$, and sparsification changes $s$. Therefore, 
\[d\downarrow\nRightarrow P\downarrow\]
 unless the architecture or transmitted representation is a function of $d$. Fed-FeRe \cite{r11} demonstrates feature-side savings in its implementation but not a universal property of feature selection. SPIoT \cite{r12} changes active model structure, whereas CFMD-i \cite{r10}, Kolluru et al. \cite{r16}, and Liu et al. \cite{r3} operate directly on transmitted representations. FORT-IDS \cite{r9} and Albanbay et al. \cite{r4} expose device-level consequences of model capacity. Feature-distribution approaches including FedBN, StatAvg, and data-aware sampling \cite{r30}, \cite{r40}, \cite{r41} further show that feature handling and payload size are distinct.

\subsection{Participation, Clustering, and Convergence}

From (\ref{eq:dense}), reducing $|S_r|$ lowers dense per-round communication, but cost to a target performance is proportional to 
\[Pb\sum_{r=1}^{R_{target}}m_r\]
 where $R_{\mathrm{target}}$ denotes the round at which the chosen target criterion is reached. Fewer clients therefore do not guarantee lower total communication if $R_{\mathrm{target}}$ changes. PerFLID \cite{r15} shows that selection affects convergence but does not report byte savings. Oort and FedCS optimize participation rather than payload representation \cite{r5}, \cite{r7}. Convergence and adaptation also depend on optimizer and heterogeneity treatment \cite{r27,r28,r29,r30}, while matching, personalization, multitask learning, and clustered optimization can add local/server state and computation \cite{r33,r34,r35,r36,r37,r38}. For a clustering scheme that explicitly compares all participating model vectors, an $O(m_r^2 P)$ pairwise-similarity term is a useful derived illustration, not a universal complexity for clustered FL.

\subsection{Cost Shifting and Deployment Evidence}

Efficiency mechanisms frequently transform or relocate cost rather than eliminating deployment cost. Sentinel \cite{r13} reduces exchange by sharing the student while teacher/student training and storage remain local. FORT-IDS \cite{r9} directly measures latency, memory, utilization, and energy after compression, but its device evidence is stronger than its end-to-end FL traffic accounting. ARFA \cite{r8} reports resource-oriented results using virtual device tiers rather than physical Raspberry Pi/Arduino validation. FATE-X \cite{r14} reports communication, runtime, and energy within a serverless evaluation model that is not equivalent to device-level power-meter measurement. CFMD-i \cite{r10} combines multiple communication mechanisms, so its reported traffic reduction does not imply zero compression or server-side overhead. Security-oriented FL-IDS similarly incurs encryption, filtering, or robust-aggregation work \cite{r39}, \cite{r42,r43,r44}.

Table~\ref{tab:mechanisms} translates the mechanism map into compact relations for local training, uplink, downlink, storage, inference, and additional overhead, while distinguishing reported relationships from effects analytically derived under the stated assumptions.

Table~\ref{tab:mechanisms} emphasizes that the mechanisms do not optimize a common scalar quantity. Several reduce one deployment-cost component while retaining or increasing another, which is why their effects must be interpreted component by component.

\input{table2}

\section{Comparative Findings}
\input{table3}

Table~\ref{tab:coverage} records the provenance of evidence for each deployment dimension across the selected 11-study corpus. M, P, D, Q, and NR denote direct measurement, numerical proxy, analytically derived evidence, qualitative evidence, and not reported, respectively; these categories describe evidence provenance rather than study quality.

In Table III, Bytes, Rounds, Train, Model, Mem., Infer., HW, Net., and Det. denote communication bytes, communication rounds, training time, model size, memory, inference latency, physical hardware, network impairment, and detection trade-off, respectively. The evidence categories are defined as M for direct measurement, P for numerical proxy, D for analytically derived evidence, Q for qualitative evidence, and NR for not reported. These categories characterize evidence provenance rather than study quality.

Table~\ref{tab:coverage} supports five corpus-level findings within the selected 11-study corpus. First, communication is the most broadly represented cost dimension, but direct communication-byte evidence remains limited: 4/11 studies are coded M, 2/11 P, 3/11 D, 1/11 Q, and 1/11 NR. Direct energy evidence occurs in 3/11, while explicit network-impairment measurement appears in 1/11. These are corpus counts rather than literature-wide statistics.

Second, clear physical-edge validation appears in 2/11 studies: FORT-IDS \cite{r9} and Albanbay et al. \cite{r4}. ARFA \cite{r8} is excluded because its Raspberry Pi/Arduino classes are virtual resource tiers. Simulated specifications, parameter count, or feature count do not by themselves establish device latency, thermal behavior, or energy.

Third, cost is frequently shifted. Student-only exchange lowers Sentinel's communication boundary while retaining teacher/student cost \cite{r13}; fewer selected clients can alter rounds-to-target \cite{r15}, \cite{r5}; sparse or quantized updates add metadata, residual, or encoding work \cite{r21,r22,r23,r24,r25,r26}; and clustered optimization adds grouping cost \cite{r31}, \cite{r32}.

Fourth, reduction percentages are not a common scale. CFMD-i's communication-volume reduction \cite{r10}, Fed-FeRe's per-epoch/client transmission reduction \cite{r11}, Kolluru et al.'s uplink compression factor \cite{r16}, and Liu et al.'s runtime proxy \cite{r3} use different accounting boundaries. Dataset diversity further limits comparison: UNSW-NB15 \cite{r48}, CICIDS2017 \cite{r49}, CICIoT2023 \cite{r50}, TON\_IoT \cite{r51}, and Bot-IoT \cite{r52} differ in feature spaces, attack composition, and traffic generation.

Fifth, deployment evidence is strongest when multiple cost dimensions are reported with detection performance. FORT-IDS \cite{r9} couples detection with latency, peak memory, utilization, and energy; Albanbay et al. \cite{r4} jointly report model/runtime and edge-resource behavior. Parameter count, feature count, or sparsity level evidences only part of the deployment vector.

\section{Implications And Limitations}

An efficiency claim should be tied to the quantity actually measured. Future FL-IDS evaluations should identify the accounting boundary; distinguish uplink from downlink; report model/update size, participating clients, rounds or time-to-target, local training time, inference latency, memory/model footprint, energy when relevant, hardware/testbed conditions, relevant network impairment, detection trade-off, baseline, and stopping criterion. Privacy and robustness mechanisms should likewise expose added cryptographic, filtering, or aggregation cost \cite{r39}, \cite{r42,r43,r44}.

The analysis is intentionally bounded: it is a targeted comparative evidence analysis rather than a systematic review, and 11 studies form the central corpus. Broader designs such as D\"{I}oT and Fed-IIoT \cite{r45}, \cite{r46} remain contextual. Heterogeneous datasets, models, client construction, baselines, and hardware prevent meta-analysis or global ranking. Some cost relations are analytically derived rather than directly measured; NR denotes missing evidence, not zero cost or poor performance.

\section{Conclusion}

Deployment efficiency in federated IoT intrusion detection is multidimensional: communication, computation, storage, inference, energy, and security overhead are distinct. Efficiency labels often refer to different accounting boundaries, and reducing payload, participation, or model size can relocate burden to computation, metadata, storage, convergence, or aggregation. Cross-study reductions are therefore not automatically comparable. Deployment claims are most defensible when cost is tied to an explicit accounting boundary and reported with detection consequences under stated hardware and federation settings. Future FL-IDS evaluation should report cost and detection evidence jointly rather than treating a single proxy as system-level efficiency. More consistent reporting of deployment metrics would also make future cross-study comparisons substantially more meaningful and reproducible.

\end{document}

%% file: table1.tex
\begin{table*}[!t]
\caption{Evidence Matrix of Deployment-Efficient FL-IDS Studies}
\label{tab:evidence}
\centering\scriptsize\setlength{\tabcolsep}{2pt}\renewcommand{\arraystretch}{1.0}
\begin{tabularx}{\textwidth}{@{}p{.078\textwidth}p{.085\textwidth}p{.06\textwidth}p{.105\textwidth}p{.08\textwidth}YYp{.075\textwidth}Yc@{}}
\toprule
\textbf{Study}&\textbf{Dataset}&\textbf{Clients}&\textbf{Mechanism}&\textbf{Detector}&\textbf{Communication Evidence}&\textbf{Compute / Memory / Energy}&\textbf{Hardware}&\textbf{Detection Impact}&\shortstack[l]{\textbf{Evidence}\\\textbf{Type}}\\\midrule
CFMD-i \cite{r10}&KDD99, AWID, CICIDS17&NR*&SVD + differential + adaptive + quantized exchange&Multidomain AD&M: $>95\%$ reported communication-volume reduction&NR&NR&4--12\% F1 improvement vs reported baselines&M\\
Fed-FeRe \cite{r11}&CIC-ToN-IoT&5&$\chi^2$ feature reduction&GRU&M: 2.11\% lower data transmission vs FedAvg in reported IID setting&GPU utilization measured&GTX 1660 Ti&+3.06\% precision reported&M\\
SPIoT \cite{r12}&UNSW-NB15, CICIoT23&50&Structured sparsity&1-D residual net&D: sparse-uplink complexity; byte total NR&Compute/storage analyzed&RTX 4090 server&Sparsity--accuracy trade-off&D\\
ARFA \cite{r8}&Three IoT datasets&100 virtual&Resource-aware model scaling&Lightweight CNN&Q: communication benefit&M: memory, latency, energy&Virtual resource tiers&Detection performance reported&M\\
Kolluru et al. \cite{r16}&NF-UQ-NIDS-v2&2 shown; total NR&Sparsification + 8-bit + Top-k&LR&M: up to $30\times$ uplink-payload reduction&Per-round latency measured&Non-edge testbed&Detection performance reported&M\\
Sentinel \cite{r13}&IoTID20, 5GNIDD&10&Teacher--student KD&DNN&D/P: student-only exchange; complexity reported&Teacher 20,741; student 7,813 parameters&NR&Macro-F1/convergence reported&P\\
Liu et al. \cite{r3}&Four IIoT time-series datasets&NR&Top-k GCM&AMCNN-LSTM&P: runtime used as communication-efficiency proxy&Runtime measured&NR&Detection retained&P\\
FORT-IDS \cite{r9}&UNSW-NB15 + IoT botnet&20&Pruning + quantization + compact models&CNN family&P: compressed/model-size evidence; end-to-end FL transmitted bytes NR&M: latency, memory, utilization, energy&Pi 4, Jetson, edge GPU&On-device F1 reported&M\\
PerFLID \cite{r15}&UNSW, CICIDS17, Bot-IoT&120 in selection experiment&Clustered client selection&CNN/\allowbreak LSTM/\allowbreak CNN-BiLSTM&D/P: convergence evidence; bytes NR&Selection/\allowbreak convergence analysis&RTX 2080 Ti&+10.11\% local adaptation reported&P\\
Albanbay et al. \cite{r4}&CICIoT23&10/50/\allowbreak 100/150&Model/resource scaling&DNN/\allowbreak CNN/\allowbreak CNN-BiLSTM&NR&M: CPU, RAM, temperature, train time, latency, model size&Raspberry Pi 5&CNN favored within study's resource--accuracy comparison&M\\
FATE-X \cite{r14}&Four APT datasets&10--900&Selective updates + transfer + KD&Transferable DL&M: paper-specific communication overhead&M: runtime + energy&Serverless setting&Detection performance reported&M\\\bottomrule
\end{tabularx}\par\raggedright *NR: not reported
\end{table*}

%% file: table2.tex
\begin{table*}[!t]
\caption{Mechanism-Level Complexity and Deployment-Cost Effects}
\label{tab:mechanisms}
\centering\scriptsize\setlength{\tabcolsep}{3pt}\renewcommand{\arraystretch}{1.0}
\begin{tabularx}{\textwidth}{@{}p{.15\textwidth}YY Y Y Y Yc@{}}
\toprule
\textbf{Mechanism}&\textbf{Training}&\textbf{Uplink}&\textbf{Downlink}&\textbf{Storage}&\textbf{Inference}&\textbf{Added Cost}&\textbf{Basis*}\\\midrule
Dense FL&Baseline training cost&$Pb$&$Pb$&$Pb/8$&Baseline&Synchronization&D\\
Feature reduction&May decrease if compute depends on $d'$&Conditional&Conditional&Conditional&Conditional&Feature scoring/selection&D\\
Quantization&$\approx$ baseline&$Pq, q<b$&$Pq$ if applied&$\downarrow$ if stored quantized&Hardware-dependent&Quantize/dequantize&D\\
Update sparsification&$\approx$ baseline&$sPb$ + index metadata&Conditional&Residual state possible&$\approx$ baseline&Indices/masks/error feedback&D\\
Structured sparse submodel \cite{r12}&$\downarrow$ with active structure&Sparse values + metadata&May remain dense&$\downarrow$&$\downarrow$ if hardware exploits structure&Gating/controller&R/D\\
Client selection \cite{r5}, \cite{r7}&Selected clients only&$m_rPb$&$m_rPb$&$\approx$ baseline&$\approx$ baseline&Selection scoring; target rounds may change&D\\
Clustered FL \cite{r31}&Base + grouping&Protocol-dependent&Protocol-dependent&Cluster/model states&Personalized&Similarity/clustering&R/D\\
Knowledge distillation \cite{r13}&$\uparrow$ teacher + student&$P_Sb$&$P_Sb$&$P_T+P_S$ states&Deployed-model dependent&Distillation/\allowbreak alignment&R/D\\
Lightweight local model \cite{r4}, \cite{r9}&$\downarrow$&$\downarrow$ if $P$ smaller&$\downarrow$ if $P$ smaller&$\downarrow$&Usually $\downarrow$&Possible detection trade-off&R/D\\
Low-rank factorization \cite{r10}&Factorization work $\uparrow$&$\rho(a+c)b$&Same if applied&$\downarrow$&Architecture-dependent&Decomposition/\allowbreak reconstruction&R/D\\
Secure aggregation \cite{r47}&Cryptographic work $\uparrow$&Protocol-dependent&Protocol-dependent&Key/protocol state&$\approx$ unchanged&Encryption/key exchange&R/D\\\bottomrule
\end{tabularx}\par\raggedright *Basis: R = relationship reported by an original study; D = analytically derived here; Q = qualitative.
\end{table*}

%% file: table3.tex
\begin{table*}[!t]
\caption{Claim-to-Evidence Coverage Across the 11-Study Analytical Corpus}
\label{tab:coverage}
\centering\scriptsize\setlength{\tabcolsep}{3.5pt}\renewcommand{\arraystretch}{1.0}
\begin{tabular*}{\textwidth}{@{\extracolsep{\fill}}lcccccccccc@{}}
\toprule
\textbf{Study}&\textbf{Bytes}&\textbf{Rounds}&\textbf{Train}&\textbf{Model}&\textbf{Mem.}&\textbf{Infer.}&\textbf{Energy}&\textbf{HW}&\textbf{Net.}&\textbf{Det.}\\\midrule
CFMD-i \cite{r10}&M&P&Q&P&NR&NR&NR&NR&M&M\\
Fed-FeRe \cite{r11}&M&NR&NR&NR&NR&NR&NR&NR&NR&M\\
SPIoT \cite{r12}&D&NR&NR&P&D&NR&NR&NR&NR&M\\
ARFA \cite{r8}&Q&Q&NR&P&M&M&M&NR&NR&M\\
Kolluru et al. \cite{r16}&M&M&M&NR&NR&NR&NR&NR&NR&M\\
Sentinel \cite{r13}&D&P&P&P&D&NR&NR&NR&NR&M\\
Liu-GCM \cite{r3}&P&NR&M&NR&NR&NR&NR&NR&NR&M\\
FORT-IDS \cite{r9}&P&M&M&M&M&M&M&M&NR&M\\
PerFLID \cite{r15}&D&M&NR&NR&NR&NR&NR&NR&NR&M\\
Albanbay et al. \cite{r4}&NR&M&M&M&M&M&NR&M&NR&M\\
FATE-X \cite{r14}&M&M&P&NR&NR&P&M&NR&NR&M\\\bottomrule
\end{tabular*}
\end{table*}